\documentclass[letter]{aa}  

\usepackage{graphicx}
\usepackage{txfonts}

\usepackage[normalem]{ulem}

\usepackage{xcolor}
\usepackage[utf8]{inputenc}
\definecolor{xlinkcolor}{cmyk}{1,0.6,0,0}

\usepackage[breaklinks=true, 
    bookmarks=false,         
     pdfnewwindow=true,      
     colorlinks=true,    
     linkcolor=xlinkcolor,     
     citecolor=xlinkcolor,     
     filecolor=xlinkcolor,  
     urlcolor=xlinkcolor,      
final=true
]{hyperref}

\usepackage{subcaption}

\newcommand{\Msun}{\ensuremath{\mathrm{M}_\odot}}
\newcommand{\hcMpc}{\ensuremath{h^{-1}}\,c\mathrm{Mpc}}
\newcommand{\DMS}{\ensuremath{\Delta_{\rm MS}}}
\newcommand{\Rg}{\ensuremath{R_{50,g}}}

\begin{document}

   \title{Blue compact dwarf analogs in TNG50 are not starbursts}

   \titlerunning{Blue compact dwarf analogs in TNG50 are not starbursts}

   \author{Ana Mitra{\v s}inovi{\' c}\inst{1,2}
          \and
          Nemanja Martinovi{\' c}\inst{3}
          \and
          Majda Pleansri\inst{1}
          \and
          Mila Popovi{\' c}\inst{1}
          \and
          Miroslav Micic\inst{1}
          \and
          Milica Mi{\' c}i{\' c}\inst{4}
          }

   \institute{$^1$Astronomical Observatory, Volgina 7, 11060 Belgrade, Serbia\\
              \email{amitrasinovic@aob.rs}\\
              $^2$Institute of Astrobiology, University Research and Innovation Center, University of Crete, Voutes Campus, 70013 Heraklion, Greece\\
              $^3$Petnica Science Center, Manastirska 49, 14104 Valjevo, Serbia\\
              $^4$Starbytes d.o.o., Dobanovačka 54đ, 11080, Belgrade, Serbia
               }

   \date{Received ...; accepted ...}

  \abstract{Blue compact dwarf galaxies (BCDs) are compact, blue systems commonly associated with intense, short-lived episodes of star formation. Locally, quiescent galaxies with the structure of BCDs outnumber them by about 30 to 1. We test whether galaxies that meet the observational BCD criteria in the TNG50 simulation are also starbursts. We applied the surface brightness and color criteria of S{\'a}nchez Almeida et al. (2008) and a star formation criterion to 1865 dwarfs of TNG50-1 with stellar masses of $10^{8.5}$--$10^{9.5}\,M_\odot$ at $z=0$, comparing the resulting BCD analogs with extended star-forming dwarfs (dIrr analogs). One dwarf in 3.7 is a BCD analog, with a density 5.8 times that of SDSS BCDs, although the samples are selected differently; only illustrative corrections bring it near the observed value. Blue compact dwarf analogs are not starbursts: their median offset from the star-forming main sequence (+0.09\,dex) and starburst fraction (3.3\%, more than 0.5\,dex above it) match those of dIrr analogs, also for stricter criteria and for star formation rates averaged over 10\,Myr to 1\,Gyr. Their in situ growth shows no excess over the last gigayear, and the reconstructed growth of merger-free analogs shows no stronger peaks over 3.5\,Gyr than in dIrr analogs. Their $g$-band half-light radii are 0.57 times their stellar half-mass radii (0.90 for dIrr analogs), and 56\% are below 2.8 times the stellar softening length. At a fixed stellar mass, they are 0.16\,dex more oxygen-rich than dIrr analogs and as metal-rich as red compact dwarfs, whereas observed BCDs are more metal-poor than their quiescent counterparts. In TNG50, a BCD-like appearance arises from steady, centrally concentrated star formation near the resolution scale. TNG50 thus reproduces the compact, blue appearance of BCDs, but not their associated starburst population. The abundance, burst statistics, and metallicities of observed BCDs therefore provide useful tests of star formation models in cosmological simulations.
  }


   \maketitle

\section{Introduction}

Blue compact dwarf galaxies (BCDs) combine a high surface brightness, blue colors, and intense star formation in metal-poor gas \citep{thuan1981, thuan1983, kunth2000, gildepaz2003}. The starburst sits on top of a compact and older stellar host \citep{papaderos1996, amorin2009}, and BCDs have higher central dynamical mass densities than dwarf irregulars (dIrrs), linking the burst to the inner shape of the potential well \citep{lelli2014}. The burst is also brief compared with the life of the host: \citet{sanchezalmeida2008} identified in the Sloan Digital Sky Survey (SDSS) the quiescent counterparts of BCDs, galaxies with the structure of BCD hosts but no burst, and found them about 30 times more numerous than BCDs, which suggests that a host spends only a few percent of its life as a BCD. The luminosity-weighted stellar ages of BCDs are below 1\,Gyr, and their gas is more metal-poor than that of their quiescent counterparts \citep{sanchezalmeida2008, sanchezalmeida2009}, as expected if the bursts are fed by the accretion of metal-poor gas \citep{sanchezalmeida2014}. Resolved stellar populations show that starbursts in dwarfs last several hundred million years \citep{mcquinn2010} and that the star formation histories of BCDs differ from those of dIrrs mainly in their current star formation rates \citep[SFRs;][]{cignoni2010}.

Cosmological simulations now resolve dwarf galaxies in representative volumes. TNG50 \citep{nelson2019b, pillepich2019} contains thousands of dwarfs of $\sim10^{9}\,\Msun$, and its compact dwarfs have been studied in detail \citep[e.g.,][]{deeley2023}. De~Almeida et~al.\ (\citeyear{dealmeida2024}, \citeyear{dealmeida2026}) traced the formation of central and satellite dwarfs that are compact for their stellar mass, including a secondary branch of the size--mass relation, and \citet{celiz2025} found that star formation in TNG50 dwarfs occurs mostly in unresolved, nonrotating central clumps, which they consider numerical in origin. These studies select compact dwarfs by their stellar structure.  Whether dwarfs selected with the observational surface brightness and color criteria for BCDs also show their characteristic starburst activity has, to our knowledge, not been tested. The question is relevant because the star-forming gas of the TNG model follows an effective equation of state \citep{springel2003,pillepich2018}, and star formation in TNG varies less on short timescales than in simulations with resolved, bursty feedback \citep{sparre2017, hopkins2018, iyer2020}. In this Letter, we apply the observational BCD criteria to TNG50 and ask whether the resulting BCD analogs are bursting; that is, whether they are physical counterparts of observed BCDs or only look like them.

\section{Simulation, sample, and methods}\label{sec:methods}

The smallest flagship box of the IllustrisTNG simulation suite\footnote{Publicly available at \url{https://www.tng-project.org/data/}.}, TNG50-1 \citep{nelson2019b,pillepich2019}, follows a periodic box of $35\,\hcMpc$ (51.7\,Mpc) on a side with the moving-mesh code \textsc{arepo} \citep{springel2010}, the TNG galaxy formation model \citep{weinberger2017, pillepich2018}, and the \citet{planck2016} cosmology. Its baryonic mass resolution is about $8.5\times10^{4}\,\Msun$, and stellar particles have a gravitational softening length of $\epsilon=288$\,pc. We used the $z=0$ snapshot of the public data release \citep{nelson2019a}.

We selected subhalos of cosmological origin (\texttt{SubhaloFlag} $\,=1$\footnote{More information is available at \url{https://www.tng-project.org/data/docs/background} in the "Numerical Considerations and Issues" subsection; see also \citet{2025PASA...42...66M} for a detailed discussion.}) with stellar masses, $M_\star$ (measured within twice the stellar half-mass radius), of $10^{8.5}$--$10^{9.5}\,\Msun$, with $M_K>-21$ \citep[Vega;][]{gildepaz2003}, and with a \texttt{SubLink} main progenitor branch \citep{rodriguezgomez2015} that exists by $z=1$, as \citet{dealmeida2026} did. Following
\citet{mitrasinovic2025}, we excluded galaxies within $2\,\hcMpc$ of a box side at $z=0$, together with galaxies whose main progenitors show mass jumps near the box boundaries. This leaves 1865 dwarfs in a volume of $9.6\times10^{4}$\,Mpc$^3$ (Appendix~\ref{app:sample}).

We used the dust-free $g$- and $r$-band absolute magnitudes of all bound stars \citep{nelson2018} and the projected radii, $R_{50}$, that enclose half of their $g$- or $r$-band light along the box $z$ axis (effectively a random viewing angle), from the stellar projected-size catalog \citep{genel2018}. The mean surface brightness within $R_{50}$ in band $x$, in mag\,arcsec$^{-2}$ for a source at $z\approx0$, is
\begin{equation}
\langle\mu_x\rangle = M_x + 5\log\left(R_{50,x}/{\rm kpc}\right) + 38.57.
\label{eq:mu}
\end{equation}
Following the SDSS adaptation by \citet{sanchezalmeida2008} of the criteria of \citet{gildepaz2003}, a dwarf is blue if $\langle\mu_g\rangle-\langle\mu_r\rangle<0.43$ and compact if $\langle\mu_g\rangle<21.83-0.47\,(\langle\mu_g\rangle-\langle\mu_r\rangle)$. A dwarf is star-forming if its instantaneous SFR, that of all gas cells bound to the subhalo (\texttt{SubhaloSFR}), lies no more than 0.5\,dex below the star-forming main sequence (SFMS) of TNG50, $\log({\rm SFR}/\Msun\,{\rm yr}^{-1})=0.812\log(M_\star/\Msun)-8.126$, which we fit to galaxies of $10^{8.5}$--$10^{10.2}\,\Msun$ while iteratively discarding those more than 1\,dex below the fit, similarly to \citet{donnari2019}. Unlike $M_\star$, this SFR is not limited to twice the stellar half-mass radius; Appendix~\ref{app:robust} also compares specific SFRs with both quantities measured within that radius. We record $\DMS$ as the offset of a galaxy from this relation. This fiducial criterion ($\DMS>-0.5$\,dex) selects star-forming galaxies, not starbursts: it is deliberately permissive, excluding only galaxies well below the SFMS (Appendix~\ref{app:robust} tests stricter thresholds). We call galaxies with $\DMS>+0.5$\,dex starbursts. Blue compact dwarf analogs are compact, blue, and star-forming; dIrr analogs are blue and star-forming but not compact; red compact dwarfs (RCDs) are compact but fail the color or star formation criterion; dwarf elliptical (dE) analogs are the rest. We did not apply the metallicity criterion of \citet{sanchezalmeida2008}, $12+\log({\rm O/H})<8.43$, because the normalizations of the simulated mass--metallicity relation \citep{torrey2019} and of the observed calibrations differ.

We flag galaxies with $\Rg<\epsilon$ or with a three-dimensional stellar half-mass radius $r_{1/2}<447$\,pc, the scale of the secondary branch of the TNG50 size--mass relation \citep{dealmeida2024}, as potentially unresolved, and call the others resolved. From the main progenitor branch, we measured the stellar mass gained in the last 1.0\,Gyr, $\Delta M_\star^{\rm 1\,Gyr}/M_\star$, which includes accreted stars. Neutral hydrogen masses come
from the \citet{gnedin2014} model in the projected variant of the catalog of \citet{diemer2018,diemer2019}. Gas-phase oxygen abundances, $12+\log({\rm O/H})$, come from the SFR-weighted oxygen and hydrogen mass fractions of the gas (Appendix~\ref{app:sample}).

\section{Results}\label{sec:results}

Of the 1865 dwarfs, 510 are BCD analogs (367 centrals and 143 satellites), 372 are dIrr analogs, 196 are RCDs, and 787 are dE analogs (Table~\ref{tab:classes}). One dwarf in 3.7 is thus a BCD analog, whereas \citet{sanchezalmeida2008} estimated one in 90 among local dwarfs. The volume density of BCD analogs, $5.3\times10^{-3}$\,Mpc$^{-3}$, is 5.8 times the $g$-band density of SDSS BCDs of all luminosities \citep{sanchezalmeida2008}, although the simulated sample spans only one order of magnitude in stellar mass. Illustrative mock observations reduce this ratio to 1.3 only under the most conservative assumptions (Appendix~\ref{app:sample}, Table~\ref{tab:abundance}). As the mass-limited TNG50 sample and the magnitude-limited SDSS sample differ in selection and completeness, this factor is not a like-for-like abundance discrepancy.

At $z=0$, 72\% of the compact dwarfs and 84\% of the compact centrals meet the color and star formation criteria, so there are 0.38 RCDs per BCD analog, and at most 2.9 in any mass bin (Table~\ref{tab:massbins}), whereas quiescent counterparts outnumber BCDs 30 to 1 in the $g$-band sample of \citet{sanchezalmeida2008}. We use this contrast as context, not as a duty-cycle measurement: RCDs are not selected in the same way as the quiescent counterparts; they are a mix of physically distinct galaxies (64\% are satellites), and a single snapshot does not trace transitions between classes. It shows only that most compact dwarfs of TNG50 meet the photometric BCD criteria at $z=0$, whereas most observed dwarfs with the structure of BCD hosts are quiescent.

\begin{table}
\caption{Medians of the four dwarf classes.}
\label{tab:classes}
\centering
\small
\setlength{\tabcolsep}{3.2pt}
\begin{tabular}{lrrrrr}
\hline\hline
 & BCD & dIrr & RCD & dE & $p_{\rm AD}$\tablefootmark{a} \\
\hline
$N$ (central/satellite) & 367/143 & 282/90 & 71/125 & 314/473 &  \\
Potentially unresolved & 156 & 0 & 41 & 0 &  \\
$R_{50,g}$ [kpc] & 0.74 & 2.45 & 0.71 & 1.74 & $<$0.001 \\
$R_{50,g}/r_{1/2}$ & 0.57 & 0.90 & 0.76 & 0.90 & $<$0.001 \\
$\Delta_{\rm MS}$ [dex] & $+0.09$ & $+0.10$ & $-0.52$ & $-0.12$ & 0.20 \\
$f(\Delta_{\rm MS}>0.5)$ [\%] & 3.3 & 3.2 & 1.0 & 0.1 & 1.00\tablefootmark{b} \\
$\Delta M_\star^{\rm 1\,Gyr}/M_\star$ [\%] & 8.9 & 10.4 & 1.6 & 1.6 & $<$0.001 \\
$12+\log({\rm O/H})$ & 8.92 & 8.76 & 8.97 & 8.78 & $<$0.001 \\
$M_{\rm H\,I}/M_\star$ & 0.63 & 1.47 & 0.06 & 0.02 & $<$0.001 \\
\hline
\end{tabular}
\tablefoot{\tablefoottext{a}{Anderson--Darling test of BCD versus dIrr analogs (full distributions, not medians; 9999 permutations; residuals at fixed $M_\star$ for O/H and $M_{\rm H\,I}/M_\star$); nominal $p$-values.}\tablefoottext{b}{Fisher's exact test.}}
\end{table}

\begin{figure*}
\centering
\includegraphics[width=0.92\hsize]{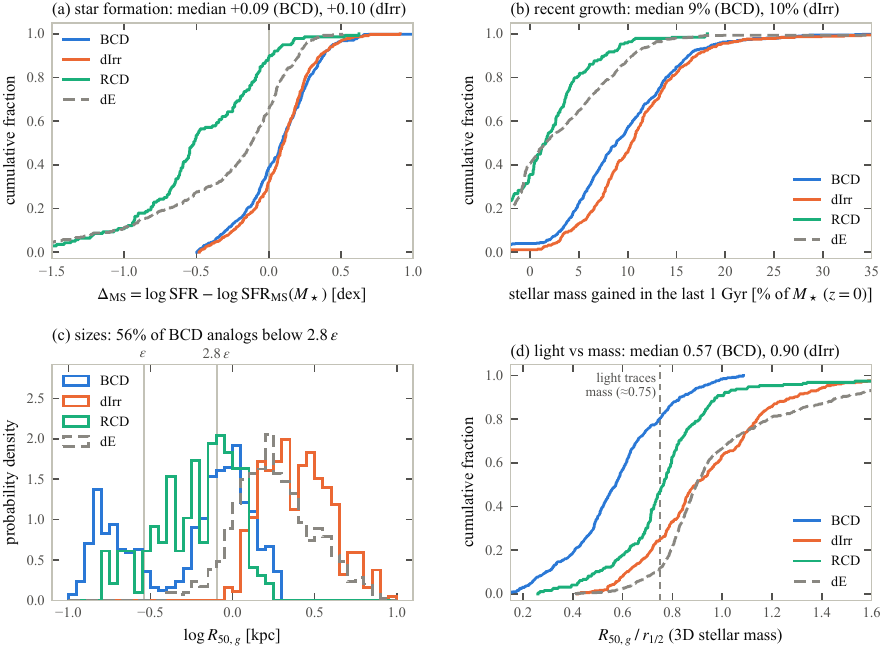}
\caption{BCD analogs in TNG50 are compact in light but not bursting. (a) Offset from the TNG50 SFMS. (b) Stellar mass gained by the main progenitor in the last 1.0\,Gyr, as a fraction of the $z=0$ stellar mass. (c) Projected $g$-band half-light radii (box $z$ axis) of the four classes; the vertical lines indicate the stellar gravitational softening length, $\epsilon=288$\,pc, and $2.8\,\epsilon$, the approximate scale below which gravitational forces are softened. (d) Ratio of $\Rg$ to the three-dimensional stellar half-mass radius; the dashed line marks 0.75, the approximate geometrical expectation for projected over three-dimensional radii of spherical systems in which light follows mass \citep{wolf2010}, not a universal value.}
\label{fig:structure}
\end{figure*}

At a fixed stellar mass, BCD analogs are 0.16\,dex more oxygen-rich than dIrr analogs (95\% interval $[+0.15,+0.18]$\,dex) and 0.37\,dex poorer in neutral hydrogen ($[-0.43,-0.31]$\,dex); their median $M_{\rm H\,I}/M_\star$ is 0.63, against 1.47 (Table~\ref{tab:classes}). They are also as metal-rich as the 140 RCDs with star-forming gas ($-0.03$\,dex, $[-0.06,+0.01]$), whereas the gas of observed BCDs is 0.37\,dex more metal-poor than that of their quiescent counterparts \citep{sanchezalmeida2008}. These SFR-weighted abundances are not identical to the nebular abundances of observed BCDs, but
neither comparison reproduces the observed deficit.

\subsection{No bursts}\label{sec:bursts}

The BCD analogs are no more star-forming than the dIrr analogs (Fig.~\ref{fig:structure}a). Their median $\DMS$ is $+0.089$\,dex, against $+0.104$\,dex for dIrr analogs (difference $-0.016$\,dex, 95\% interval $[-0.047,+0.022]$; Anderson--Darling $p=0.20$). Only 17 BCD analogs (3.3\%) are starbursts ($\DMS>+0.5$\,dex), the same fraction as among dIrr analogs (12, 3.2\%). With stricter criteria, the median $\DMS$ stays within 0.04\,dex of that of
dIrr analogs selected in the same way (Table~\ref{tab:thresholds}). Star formation rates averaged over 10\,Myr to 1\,Gyr \citep{donnari2019, pillepich2019} agree (Table~\ref{tab:sfr}): over the last 10\,Myr, both classes form stars at their 1-Gyr average rate (median ratios 0.98 and 0.96), and only 4\% of each exceed twice that rate (inside an SDSS fiber; Appendix~\ref{app:obs}).

The BCD analogs also show no excess recent growth (Fig.~\ref{fig:structure}b): over the last gigayear their main progenitors gained 8.9\% of their present stellar mass, slightly less than the 10.4\% of dIrr analogs. This growth is predominantly in situ (98\% and 95\% of the summed gain in the Stellar Assembly catalog; \citealt{rodriguezgomez2016}). Bursts within the last 3.5\,Gyr may leave detectable peaks in the stellar mass growth history. We therefore compared the largest growth rate over two consecutive snapshot intervals ($\approx0.3$\,Gyr) with the mean rate over 3.5\,Gyr for the 259 BCD and 121 dIrr analogs with complete histories, no merger in that period \citep{rodriguezgomez2017,eisert2023}, and net growth: the largest rate exceeds twice the mean, as a burst of $+0.5$\,dex lasting 0.3--1\,Gyr would, in only 18\% and 25\% of them (Appendix~\ref{app:robust}). The $\DMS$ and growth comparisons hold for centrals and satellites separately, for resolved galaxies alone, and in the other projections of the size catalog (Table~\ref{tab:robustness}); BCD analogs smaller than $\epsilon$ are also not bursting (Table~\ref{tab:sizemodes}). In TNG50, a dwarf that looks like a BCD is a steadily star-forming dwarf.

\subsection{Compact light at the resolution scale}

The high surface brightness of BCD analogs is associated with their compact light distributions (Fig.~\ref{fig:structure}c). Their median $\Rg$ is 0.74\,kpc, against 2.45\,kpc for dIrr analogs; 56\% of them have $\Rg<2.8\,\epsilon$, and 31\% have $\Rg<\epsilon$, where they form a separate peak with a median of 0.17\,kpc. Their light is much more concentrated than their stars (Fig.~\ref{fig:structure}d): the median ratio of $\Rg$ to the stellar half-mass radius is 0.57 (0.63 for resolved galaxies), whereas dIrr and dE analogs have 0.90. The projected half-mass radii are 0.74 times the three-dimensional ones in our sample (Appendix~\ref{app:sample}). The light of BCD analogs therefore comes from a central concentration of young, luminous stars. The 156 potentially unresolved BCD analogs have the most concentrated light (median ratio 0.47) and the highest offsets from the SFMS (median $+0.22$\,dex, against $+0.04$\,dex for the resolved ones).

\section{Discussion}\label{sec:discussion}

Observationally, BCDs are generally interpreted as compact stellar hosts undergoing intense episodes of star formation. TNG50 instead produces an abundant population of compact, blue dwarfs whose global star formation activity is comparable to that of extended star-forming dwarfs. Two features of the simulation can explain this behavior. First, the effective equation of state of the star-forming gas \citep{springel2003,pillepich2018} smooths star formation in time and does not resolve the collapse and dispersal of individual star-forming regions that drive bursts in simulations with resolved feedback \citep{sparre2017,hopkins2018,iyer2020}. Second, the light of most BCD analogs (56\%) is concentrated within $2.8\,\epsilon$, where gravity is softened, and a third of them are smaller than $\epsilon$. This is consistent with the central star-forming clump that \citet{celiz2025} found in TNG50 dwarfs and consider probably numerical. Such a luminous core makes a dwarf compact in light without a burst, as suggested by the potentially unresolved BCD analogs having both the most concentrated light and the
highest SFR offsets. This compactness thus arises on resolution-sensitive scales, although it is not necessarily numerical.

These results have two consequences. First, TNG50 BCD analogs should be used with caution as counterparts of observed BCDs, since their compactness and star formation activity do not fully reproduce the observed BCD phenomenon. Studies of the origin of compact TNG50 dwarfs selected by stellar size \citep{dealmeida2024,dealmeida2026} address a different question, but the secondary branch of the size--mass relation also lies within $2.8\,\epsilon$ and may therefore be affected by resolution limitations. Second, BCD statistics provide an observable test of how simulations treat star
formation on sub-kiloparsec scales: a model with realistic bursts should reproduce, in matched selections, the number of quiescent counterparts per BCD, BCDs that are younger and more metal-poor than these counterparts, and an abundance close to the observed one. Since observed BCDs have diverse histories \citep{cignoni2010, mcquinn2010}, this test concerns population statistics
rather than individual galaxies.

Our comparison has limitations. We analyzed a single resolution level; repeating the selection in TNG50-2 would show directly how much the BCD population depends on resolution. 
The observational comparison relies on illustrative corrections for dust and seeing and neglects nebular emission. Our analogs are photometric, not chemical: few pass the metallicity criterion of \citet{sanchezalmeida2008}, even shifted for TNG50 (Appendix~\ref{app:obs}). Bursts that ended more than 1\,Gyr ago are constrained only by the main progenitor growth of merger-free galaxies, at the snapshot spacing of 0.12--0.24\,Gyr.

\section{Conclusions}\label{sec:conclusions}

Applying the observational SDSS criteria to TNG50 dwarfs, we find the
following:
\begin{enumerate}
\item Blue compact dwarf analogs are common: one dwarf in 3.7 at $10^{8.5}$--$10^{9.5}\,\Msun$, and 72\% of compact dwarfs meet the BCD criteria at $z=0$.
\item They are not bursting: their median SFRs from 10\,Myr to 1\,Gyr and in situ growth over the last gigayear match or fall below those of dIrr analogs, and merger-free analogs show no stronger growth peaks over 3.5\,Gyr.
\item Their compactness lies in centrally concentrated light near the softening scale, where it is potentially sensitive to resolution.
\item They are more metal-rich and poorer in neutral hydrogen than dIrr analogs and as metal-rich as RCDs, unlike observed BCDs.
\end{enumerate}
In TNG50, BCD-like appearance arises from steady, centrally concentrated star formation near the resolution scale. Therefore, TNG50 produces an abundant population of the compact hosts of BCDs, but these galaxies do not exhibit enhanced global starburst activity. The abundance, burst statistics, and metallicities of observed BCDs offer a useful test for the star formation models of future cosmological simulations.

\begin{acknowledgements}
We thank the IllustrisTNG team for making their simulations publicly available. We also thank the reviewer for their time, effort and constructive feedback. This research was supported by the Ministry of Science, Technological Development, and Innovation of the Republic of Serbia (MSTDIRS) through contract no. 451-03-33/2026-03/200002, made with the Astronomical Observatory (Belgrade, Serbia).

\end{acknowledgements}

\bibliographystyle{aa}
\bibliography{refs}

\begin{appendix}

\section{Sample, measurements, and mock observations}\label{app:sample}

\paragraph{Sample.} After discarding subhalos that are not of cosmological origin (\texttt{SubhaloFlag} $\,=0$), we filtered 3458 candidates with $M_\star=10^{8.45}$--$10^{9.55}\,\Msun$, a margin of 0.05\,dex on either side of our mass range; 3142 of them lie within $10^{8.5}$--$10^{9.5}\,\Msun$. Of these, 36 have a \texttt{SubLink} tree whose main progenitor branch begins only after $z=1$, and they are removed. Seven others have no \texttt{SubLink} tree at all (as do two candidates in the margins); since their histories cannot be assessed, we keep them. The magnitude criterion ($M_K>-21$) then removes 406 galaxies, which leaves 2700 classified dwarfs. Periodic boundaries can cause numerical artifacts in the IllustrisTNG boxes, such as abrupt mass losses or gains of subhalos near a boundary crossing \citep{mitrasinovic2025}. We therefore excluded, in this order, the 741 classified dwarfs that lie within $2\,\hcMpc$ (2.95\,Mpc) of a box side at $z=0$, which removes 30.5\% of the volume, and 94 further galaxies whose main progenitor, while more massive than $10^{9}\,\Msun$, changed its total mass by a factor of two or more between consecutive snapshots within two snapshots of a boundary crossing or within $1\,\hcMpc$ of a box side, whether or not a merger was recorded. Of the seven galaxies without a tree, four lie in the buffer; the other three (one BCD analog and two RCDs) remain in the final sample of 1865 dwarfs, although they cannot be screened.

\paragraph{Measurements.} The half-light radii of the size catalog \citep{genel2018} agree with our own measurement from the star particles of all 3458 candidates, made with the same definition: the median logarithmic difference is $4\times10^{-5}$\,dex, and 99\% of the galaxies differ by less than $1.5\times10^{-3}$\,dex. The catalog's projected half-mass radii are 0.74 times the three-dimensional ones (median of 500 galaxies, scatter 0.03\,dex), as expected for physical kpc, and the $g$- and $r$-band radii agree to 2\%. At $10^{9}\,\Msun$, the SFMS corresponds to ${\rm SFR}=0.15\,\Msun\,{\rm yr}^{-1}$. We computed $12+\log({\rm O/H})=12+\log[(X_{\rm O}/16.00)/(X_{\rm H}/1.008)]$ from the SFR-weighted mass fractions of oxygen and hydrogen in the gas (\texttt{SubhaloGasMetalFractionsSfrWeighted}). These values exceed those obtained by scaling the total metallicity with a solar abundance pattern, $8.69+\log(Z/0.0127)$, by 0.06--0.07\,dex in every class, so the contrast between BCD and dIrr analogs changes only from $+0.18$ to $+0.16$\,dex.

\paragraph{Mock observations.} The TNG50 photometry includes neither dust nor the seeing of the SDSS images, whose magnitudes \citet{sanchezalmeida2008} corrected only for Galactic extinction. We therefore applied simple, illustrative corrections cumulatively (Table~\ref{tab:abundance}). At $M_\star=10^{9}\,\Msun$, the Balmer decrements of SDSS star-forming galaxies give a median attenuation $A_{{\rm H}\alpha}=0.34$\,mag with a scatter of
about 0.3\,mag \citep{garn2010}. With the curve of \citet{calzetti2000} and a stellar continuum reddening 0.44 times the nebular one, this corresponds to $A_g=0.2$ and $E(g-r)=0.05$ for the stars, and the $+1\sigma$ attenuation to $A_g=0.4$ and $E(g-r)=0.10$. For the seeing, we added in quadrature to both half-light radii the half-width at half-maximum of a Gaussian point spread function with the median SDSS seeing (FWHM of 1.4\arcsec\ in $r$;
\citealt{adelmanmccarthy2007}), which is 0.43\,kpc at $z=0.03$, within the redshift range of the SDSS sample ($z<0.05$; \citealt{sanchezalmeida2008}). This is exact for Gaussian light profiles and approximate otherwise; at $z=0.03$, $\epsilon$ and $2.8\,\epsilon$ correspond to 0.46\arcsec\ and 1.30\arcsec, below the seeing. We then excluded potentially unresolved galaxies, used the face-on projection of the size catalog, and doubled the attenuation. Dust and seeing remove a fifth of the BCD analogs; the resolution flag and the face-on view remove a further 61\% of the remainder. Only the combination of all steps brings the density close to that of the SDSS. These steps are not a full mock-SDSS analysis: the SDSS density sums BCDs of all luminosities, which makes it an upper limit for our mass range, but it comes from a magnitude-limited survey with its own selection and
completeness limits.

\begin{table}[ht!]
\caption{BCD analogs after successive mock-observation steps.}
\label{tab:abundance}
\centering
\small
\setlength{\tabcolsep}{3pt}
\begin{tabular}{lrrrr}
\hline\hline
Step & $N_{\rm BCD}$ & One in & $n_{\rm BCD}$ [Mpc$^{-3}$] & $n/n_{\rm SA08}$ \\
\hline
TNG50 as measured (box $z$) & 510 & 3.7 & $5.3\times10^{-3}$ & 5.8 \\
+ dust ($A_g=0.2$) & 436 & 4.3 & $4.5\times10^{-3}$ & 4.9 \\
+ SDSS seeing ($z=0.03$) & 399 & 4.7 & $4.2\times10^{-3}$ & 4.5 \\
+ resolved only & 247 & 7.6 & $2.6\times10^{-3}$ & 2.8 \\
+ face-on view & 157 & 11.9 & $1.6\times10^{-3}$ & 1.8 \\
+ dust ($A_g=0.4$) & 113 & 16.5 & $1.2\times10^{-3}$ & 1.3 \\
\hline
\end{tabular}
\tablefoot{Steps are cumulative and illustrative, not a full mock-SDSS
analysis. ``One in'' gives the number of dwarfs per BCD analog;
$n_{\rm SA08}=9.2\times10^{-4}$\,Mpc$^{-3}$ is the $g$-band density of SDSS
BCDs of all luminosities \citep{sanchezalmeida2008}.}
\end{table}

\paragraph{Correspondence with the SDSS samples.}
\citet{sanchezalmeida2008} selected quiescent counterparts (QBCDs) as
galaxies resembling BCD hosts, and BCDs turn out to be the QBCDs with the
largest H$\alpha$ equivalent widths. The ratio of about 30 QBCDs per BCD is
integrated over all luminosities, but the two luminosity functions have
similar shapes apart from the scaling and the dimming expected at the end of
a burst, so it depends little on luminosity. Our RCDs, compact dwarfs that
fail the color or star formation criterion, are a different selection. The
RCD-to-BCD ratio of TNG50 rises with stellar mass from 0.22 to 2.9, as the
fraction of compact dwarfs that are BCD analogs falls from 82\% to 26\%, with
only 11 BCD analogs in the highest bin (Table~\ref{tab:massbins}). Without an
equivalent selection, we use the observed ratio only as context. 

\begin{table}[ht!]
\caption{Compact dwarfs per stellar-mass bin.}
\label{tab:massbins}
\centering
\small
\setlength{\tabcolsep}{3pt}
\begin{tabular}{lrrrrr}
\hline\hline
$\log(M_\star/\Msun)$ & $N$ & $N_{\rm BCD}$ & One in & RCD/BCD & $f_{\rm BCD}$ [\%] \\
\hline
8.50--8.75 & 721 & 236 & 3.1 & 0.22 & 82 \\
8.75--9.00 & 593 & 172 & 3.4 & 0.32 & 76 \\
9.00--9.25 & 434 & 91 & 4.8 & 0.64 & 61 \\
9.25--9.50 & 117 & 11 & 10.6 & 2.91 & 26 \\
\hline
\end{tabular}
\tablefoot{``One in'' gives the number of dwarfs per BCD analog; $f_{\rm BCD}$ is the fraction of compact dwarfs (BCD analogs and RCDs) that are BCD analogs.}
\end{table} 

\section{Robustness}\label{app:robust}

The $p$-values in this appendix are nominal, without correction for the number of tests, and we use them as robustness comparisons; $p_{\rm AD}$ compares full distributions, not medians.

\paragraph{Subsamples and projections.} Table~\ref{tab:robustness} repeats the comparison of BCD and dIrr analogs for centrals and satellites, for resolved galaxies, and with the classes recomputed from the face-on and smallest edge-on projections of the size catalog. In no case do the BCD analogs lie significantly above the dIrr analogs relative to the SFMS (where positive, the difference is 0.01\,dex), and in all cases they gained less stellar mass in the last Gyr and have more concentrated light. Resolved BCD analogs even lie slightly below the dIrr analogs ($+0.04$ versus $+0.10$\,dex). The number of BCD analogs depends on the viewing angle, from 386 face-on to 685 in the smallest edge-on view; 75\% of the BCD analogs selected along the box $z$ axis (64\% of the resolved ones) are BCD analogs
in all five projections.

\begin{table}[ht!]
\caption{BCD versus dIrr analogs in subsamples and other projections.}
\label{tab:robustness}
\centering
\footnotesize
\setlength{\tabcolsep}{2.3pt}
\begin{tabular}{lcrrcc}
\hline\hline
Sample & $N$ & \multicolumn{2}{c}{$\Delta_{\rm MS}$ [dex]} & Gain [\%] & $R_{50,g}/r_{1/2}$ \\
 & & BCD/dIrr & $p_{\rm AD}$ & BCD/dIrr & BCD/dIrr \\
\hline
Fiducial (box $z$) & 510/372 & $+0.09$/$+0.10$ & 0.20 & 8.9/10.4 & 0.57/0.90 \\
Centrals & 367/282 & $+0.10$/$+0.11$ & 0.06 & 9.8/10.8 & 0.58/0.92 \\
Satellites & 143/90 & $+0.06$/$+0.05$ & 0.64 & 7.0/8.7 & 0.54/0.86 \\
Resolved only & 354/372 & $+0.04$/$+0.10$ & 0.002 & 7.6/10.4 & 0.63/0.90 \\
Face-on view & 386/422 & $+0.10$/$+0.11$ & 0.06 & 9.1/10.4 & 0.57/1.19 \\
Smallest edge-on & 685/299 & $+0.08$/$+0.07$ & 0.26 & 8.8/10.3 & 0.55/0.70 \\
\hline
\end{tabular}
\tablefoot{$N$: number of BCD/dIrr analogs. Gain: stellar mass gained in
the last 1.0\,Gyr, $\Delta M_\star^{\rm 1\,Gyr}/M_\star$. Classes are
recomputed with the half-light radii of the given projection in the last two
rows. $p_{\rm AD}$: Anderson--Darling test of $\Delta_{\rm MS}$, BCD versus dIrr
analogs (9999 permutations).}
\end{table}

\paragraph{Size modes.} The BCD analogs with $\Rg<\epsilon$ form a separate peak (Fig.~\ref{fig:structure}c). This mode (156 galaxies) is less massive than the rest (median $\log M_\star=8.69$, against 8.85) and slightly more star-forming: against dIrr analogs matched in stellar mass, its median $\DMS$ is 0.07\,dex higher (95\% interval $[+0.02,+0.15]$), whereas that of the other mode is 0.07\,dex lower ($[-0.12,-0.02]$; Table~\ref{tab:sizemodes}). The small mode holds 10 of the 17 starbursts (6.4\%, against 3.2\% for all dIrr analogs, Fisher $p=0.10$, and 1.9\% for the matched ones) and is more
oxygen-rich ($+0.22$\,dex at fixed mass, against $+0.13$\,dex for the other mode). Neither mode is bursting: their median ${\rm SFR}_{10}/{\rm SFR}_{1000}$ are 0.93 and 1.00, and 3.8\% and 4.0\% exceed 2, as for dIrr analogs (4.0\%); their in situ growth over the last Gyr (11.6\% and 7.5\%) matches or falls below that of their matched dIrr analogs (11.1\% and 10.2\%). Splitting at 0.20 or 0.40\,kpc instead of $\epsilon$ changes the median offsets and
ratios by at most 0.02\,dex.

\paragraph{Stricter star formation criteria.} Table~\ref{tab:thresholds} recomputes the classes with $\DMS>0$, $+0.3$, and $+0.5$\,dex. At every threshold, the median $\DMS$ of BCD analogs lies within 0.04\,dex of that of dIrr analogs; the only formally significant difference, $+0.03$\,dex for $\DMS>0$ ($p_{\rm AD}=0.04$), is an order of magnitude smaller than the 0.5\,dex that defines a starburst. At every threshold, BCD analogs also gained less stellar mass in the last Gyr, have more concentrated light, and are more oxygen-rich (by 0.16--0.27\,dex) and poorer in neutral hydrogen (by 0.24--0.37\,dex) at fixed stellar mass than dIrr analogs. With $\DMS>+0.5$, BCD analogs are only 2.4\% of the compact
dwarfs, but among star-forming dwarfs the starburst fraction does not depend on compactness (3.3 and 3.2\%), and the photometric SDSS criteria would also select the steadily star-forming compact dwarfs.

\begin{table}[ht!]
\caption{BCD versus dIrr analogs for stricter star formation criteria.}
\label{tab:thresholds}
\centering
\footnotesize
\setlength{\tabcolsep}{1.9pt}
\begin{tabular}{lcrrccc}
\hline\hline
Criterion & $N$ & \multicolumn{2}{c}{$\Delta_{\rm MS}$ [dex]} & Gain [\%] & $R_{50,g}/r_{1/2}$ & $\delta$(O/H) \\
 & & BCD/dIrr & $p_{\rm AD}$ & BCD/dIrr & BCD/dIrr & [dex] \\
\hline
$\Delta_{\rm MS}>-0.5$ & 510/372 & $+0.09$/$+0.10$ & 0.20 & 8.9/10.4 & 0.57/0.90 & $+0.16$ \\
$\Delta_{\rm MS}>0$ & 313/253 & $+0.22$/$+0.18$ & 0.04 & 11.4/11.7 & 0.59/0.97 & $+0.17$ \\
$\Delta_{\rm MS}>+0.3$ & 94/55 & $+0.39$/$+0.41$ & 0.69 & 14.2/16.5 & 0.53/1.09 & $+0.21$ \\
$\Delta_{\rm MS}>+0.5$ & 17/12 & $+0.62$/$+0.58$ & 0.15 & 16.5/19.5 & 0.53/0.91 & $+0.27$ \\
\hline
\end{tabular}
\tablefoot{The first row is the fiducial criterion. $\delta$(O/H): BCD minus
dIrr analogs at fixed $M_\star$. Other columns as in Table~\ref{tab:robustness}.}
\end{table}

\begin{figure}[ht!]
\centering
\includegraphics[width=\hsize]{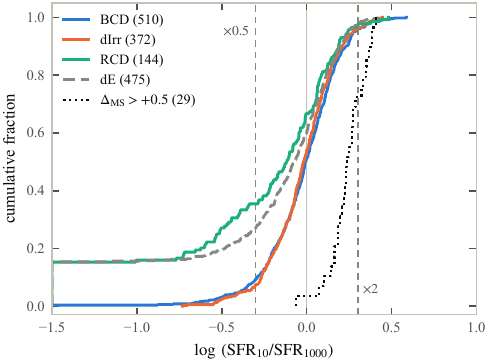}
\caption{Cumulative distributions of the ratio of the SFRs averaged over the last 10\,Myr and 1\,Gyr (all bound stars), for galaxies with star formation in the last Gyr; those without star formation in the last 10\,Myr are placed at the left edge. The dotted line shows the 29 BCD and dIrr analogs with $\DMS>+0.5$\,dex; the dashed lines mark ratios of 0.5 and 2.}
\label{fig:sfrcdf}
\end{figure}

\paragraph{Time-averaged star formation.} Table~\ref{tab:sfr} compares SFRs averaged over 10, 100, and 1000\,Myr. The median specific SFRs of BCD and dIrr analogs agree within 0.03\,dex on every timescale, and their instantaneous SFRs equal the 10-Myr averages (median differences below 0.01\,dex). With these averages in place of the instantaneous SFR, 4.5\%, 4.3\%, and 1.2\% of BCD analogs and 4.6\%, 3.2\%, and 0.5\% of dIrr analogs lie more than 0.5\,dex above the SFMS (Fisher $p\geq0.48$). The 1-Gyr distributions nevertheless differ ($p_{\rm AD}=0.005$), in width rather than in median (interquartile ranges 0.34 and 0.23\,dex): more BCD analogs have high 1-Gyr specific SFRs (9.6\% versus 3.5\% above $10^{-9.4}$\,yr$^{-1}$). Three-quarters of these 49 BCD analogs are
potentially unresolved, and they are not bursting now (median ${\rm SFR}_{10}/{\rm SFR}_{1000}=0.76$). The SFR over the last 10\,Myr exceeds twice the 1-Gyr average in 3.9\% and 4.0\% of BCD and dIrr analogs (Fisher $p=1.00$; Fig.~\ref{fig:sfrcdf}), and that over the last 100\,Myr in 1.6\% and 0.5\% ($p=0.20$). A decline below half the 1-Gyr average over the last 100\,Myr, as after a burst or during quenching, is found in 3.5\% and 1.3\% ($p=0.05$); these 18
BCD analogs lie below the SFMS today (median $\DMS=-0.25$). The ratios respond to bursts: the 17 BCD and 12 dIrr analogs with $\DMS>+0.5$ have median ${\rm SFR}_{10}/{\rm SFR}_{1000}=1.85$ and 1.68. The SFMS offsets of Sect.~\ref{sec:methods} combine the total SFR with
$M_\star$ within $2r_{1/2}$. When both the SFR and $M_\star$ are measured within twice the stellar half-mass radius, BCD analogs have 0.05--0.08\,dex higher specific SFRs on every timescale ($p_{\rm AD}<0.001$). This is a genuine difference in where stars form: star formation is more centrally concentrated in BCD analogs, as in observed BCDs \citep{hunter2004}, but their ratios of recent to 1-Gyr SFRs are again the same, so the excess is spatial, not temporal (Appendix~\ref{app:obs}).

\begin{table}[ht!]
\caption{Time-averaged star formation of BCD and dIrr analogs.}
\label{tab:sfr}
\centering
\footnotesize
\setlength{\tabcolsep}{2.5pt}
\begin{tabular}{lrrcc}
\hline\hline
Quantity & BCD & dIrr & BCD$-$dIrr & $p_{\rm AD}$ \\
\hline
$\log\,{\rm sSFR}_{10}$ & $-9.69$ & $-9.66$ & $-0.02$ $[-0.06,+0.02]$ & 0.52 \\
$\log\,{\rm sSFR}_{100}$ & $-9.68$ & $-9.68$ & $0.00$ $[-0.04,+0.03]$ & 0.33 \\
$\log\,{\rm sSFR}_{1000}$ & $-9.66$ & $-9.66$ & $0.00$ $[-0.04,+0.04]$ & 0.005 \\
$\log\,({\rm SFR}_{10}/{\rm SFR}_{1000})$ & $-0.01$ & $-0.02$ & $+0.01$ $[-0.02,+0.04]$ & 0.50 \\
$\log\,({\rm SFR}_{100}/{\rm SFR}_{1000})$ & $-0.01$ & $-0.01$ & $+0.01$ $[-0.02,+0.02]$ & 0.19 \\
$\log\,{\rm sSFR}_{10}$, $<2r_{1/2}$ & $-9.75$ & $-9.82$ & $+0.07$ $[+0.03,+0.11]$ & $<$0.001 \\
$\log\,{\rm sSFR}_{1000}$, $<2r_{1/2}$ & $-9.73$ & $-9.81$ & $+0.08$ $[+0.04,+0.11]$ & $<$0.001 \\
\hline
\end{tabular}
\tablefoot{SFRs averaged over 10, 100, and 1000\,Myr from the star particles
of all bound stars \citep{donnari2019, pillepich2019}; specific SFRs (in
yr$^{-1}$) are relative to $M_\star$ within $2r_{1/2}$, as for $\Delta_{\rm MS}$,
and the last two rows use only stars within $2r_{1/2}$. BCD$-$dIrr: difference
of the medians and its 95\% bootstrap interval. $p_{\rm AD}$ as in
Table~\ref{tab:robustness}.}
\end{table}

\begin{table}[ht!]
\caption{BCD analogs in the two modes of the size distribution.}
\label{tab:sizemodes}
\centering
\small
\setlength{\tabcolsep}{2.5pt}
\begin{tabular}{lrrrrrrr}
\hline\hline
Sample & $N$ & $\log M_\star$ & $\Delta_{\rm MS}$ & $f_{\rm SB}$ & $\log\frac{{\rm SFR}_{10}}{{\rm SFR}_{1000}}$ & Gain & $\delta$(O/H) \\
 & & & [dex] & [\%] & & [\%] & [dex] \\
\hline
BCD, $\Rg<\epsilon$ & 156 & 8.69 & $+0.22$ & 6.4 & $-0.03$ & 11.6 & $+0.22$ \\
\quad matched dIrr & 156 & 8.69 & $+0.15$ & 1.9 & $0.00$ & 11.1 & \\
BCD, $\Rg\geq\epsilon$ & 354 & 8.85 & $+0.04$ & 2.0 & $0.00$ & 7.5 & $+0.13$ \\
\quad matched dIrr & 354 & 8.85 & $+0.11$ & 0.8 & $-0.01$ & 10.2 & \\
dIrr, all & 372 & 8.85 & $+0.10$ & 3.2 & $-0.02$ & 10.3 & \\
\hline
\end{tabular}
\tablefoot{Medians. Matched dIrr analogs are, for each galaxy of the mode, the dIrr analog closest in stellar mass (with replacement); $f_{\rm SB}$ is the fraction with $\Delta_{\rm MS}>+0.5$\,dex; Gain is the stellar mass formed in situ in the last Gyr, in percent of $M_\star$ at $z=0$; $\delta$(O/H) is the O/H residual at fixed $M_\star$ relative to the matched dIrr analogs. Splitting at 0.20 or 0.40\,kpc instead of $\epsilon$ changes the median offsets and ratios by at most 0.02\,dex.}
\end{table}

\paragraph{In situ growth and past bursts.} In the Stellar Assembly catalog \citep{rodriguezgomez2016, rodriguezgomez2017}, the in situ stellar mass of BCD and dIrr analogs grew in the last Gyr by 8.8\% and 10.3\% of the present stellar mass (difference $-1.5$ percentage points, 95\% interval $[-2.4,-0.5]$), while ex situ stars added a median of zero and more than 1\% of the present mass in only 3.5\% and 4.6\% of them. In the merger history catalog \citep{rodriguezgomez2017, eisert2023}, which counts mergers of any stellar mass ratio, 85\% of BCD and 82\% of dIrr analogs had no merger in the last Gyr, and their growth (8.7\% and 10.1\%) shows the same difference. For the 259 BCD and 121 dIrr analogs with complete main progenitor histories, no merger in the last 3.5\,Gyr (since snapshot 78), and net growth over that time, we computed the largest growth rate, ${\rm d}\ln M_\star/{\rm d}t$, over two consecutive snapshot intervals (0.30--0.39\,Gyr), relative to the mean rate over the 3.5\,Gyr. To calibrate this ratio, consider a constant SFR with one burst of $+0.5$\,dex (a factor $10^{0.5}\simeq3.2$) lasting a time $D$, measured over a window of 0.33\,Gyr, with stellar mass loss affecting all rates alike. The mean rate over 3.5\,Gyr is then $1+2.16\,D/(3.5\,{\rm Gyr})$ times the baseline, and the largest rate is 3.2 times the baseline for $D\geq0.33$\,Gyr (3.0 times for $D=0.3$\,Gyr), so the ratio is 2.5, 2.4, and 2.0 for $D=0.3$, 0.5, and 1\,Gyr. The median ratio is 1.56 for BCD analogs and 1.60 for dIrr analogs ($p_{\rm AD}=0.45$), and it exceeds 2 in 18\% and 25\% of them (Fisher $p=0.13$); with one or three intervals, the BCD analogs again show no significant excess of peaks ($p=0.73$ and 0.26). The diagnostic responds to bursts: the 29 BCD and dIrr analogs with $\DMS>+0.5$ grew in the last snapshot interval at 1.5 times their mean rate, against 0.8 for all BCD and dIrr analogs.

\section{Observational correspondence}\label{app:obs}

\begin{figure*}[ht!]
\centering
\includegraphics[width=0.92\hsize]{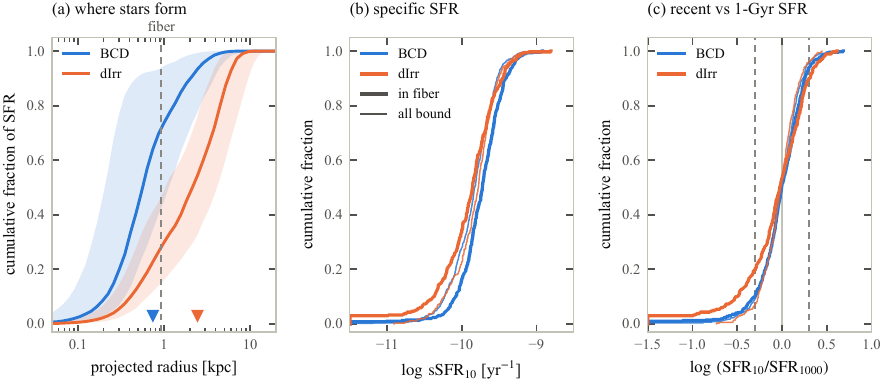}
\caption{Star formation inside an SDSS fiber. (a) Median cumulative fraction
of the instantaneous SFR within a projected radius (box $z$), with the
16th--84th percentile range; the dashed line marks the fiber radius at
$z=0.03$ (0.93\,kpc) and the triangles the median $\Rg$. (b) Specific SFR
over the last 10\,Myr inside the fiber (thick) and for all bound stars
(thin). (c) Ratio of the SFRs averaged over 10\,Myr and 1\,Gyr, likewise;
the dashed lines mark ratios of 0.5 and 2. Galaxies without star formation
in the last 10\,Myr inside the fiber (0.8\% of BCD and 3.0\% of dIrr
analogs) are placed at the left edge.}
\label{fig:aperture}
\end{figure*}

\paragraph{Aperture.} Observed BCDs are recognized by the H$\alpha$
equivalent widths measured in SDSS spectra \citep{sanchezalmeida2008}, which
sample a fiber of 3\arcsec\ diameter, 0.93\,kpc in radius at $z=0.03$. We
therefore measured, from the particles and in the box-$z$ projection, the
instantaneous SFR of the gas cells, the SFRs averaged over 10 to 1000\,Myr
from the initial masses of young star particles, and the stellar mass
inside this aperture, without seeing (Fig.~\ref{fig:aperture}); summed over
all particles, and within $2r_{1/2}$, they reproduce the catalog values to
within 0.002\,dex. In both classes, half of the instantaneous SFR lies
within about $\Rg$ (median ratios 0.95 and 0.96), so star formation follows
the light; relative to the stellar mass, it is more concentrated in BCD
analogs (0.53 and 0.86 times $r_{1/2}$). With median half-SFR radii of 0.56
and 2.15\,kpc, the fiber contains 73\% of the 10-Myr SFR of BCD analogs, but
only 27\% of that of dIrr analogs. Inside it, BCD analogs have 0.13\,dex
higher specific SFRs ($[+0.09,+0.18]$, $p_{\rm AD}<0.001$), but no stronger
recent enhancement: 5.9\% of them formed stars over the last 10\,Myr at
more than twice their 1-Gyr rate, against 9.9\% of dIrr analogs (Fisher
$p=0.03$; median ratios 0.99 and 0.94). The 10-Myr ratios of dIrr analogs
are more widely spread ($p_{\rm AD}=0.003$), as expected for fibers that
hold a median of only about five star particles younger than 10\,Myr,
against ten in BCD analogs; over 100\,Myr, the ratios agree
($p_{\rm AD}=0.31$). Fibers at $z=0.02$ and 0.05 (0.63 and 1.51\,kpc) give
the same result. The full-subhalo SFR thus measures the global activity, and
the fiber the central concentration that TNG50 BCD analogs share with
observed BCDs; neither indicates a burst.

\paragraph{Metallicity criterion.} \citet{sanchezalmeida2008} also required
$12+\log({\rm O/H})<8.43$. On the scaled-solar scale, TNG50 dwarfs lie
0.22\,dex above the observed mass--metallicity relation
\citep{carleton2025}, and our direct O/H runs a further 0.07\,dex higher.
With the limit shifted by 0.22\,dex, only 21 BCD analogs (4.1\%) and 142
dIrr analogs pass; shifts of 0.3 and 0.4\,dex keep 13.5\% and 42.7\% of the
BCD analogs, and without a shift only one passes (Table~\ref{tab:metalcut}).
For every shift, the metal-poor BCD analogs have the same median $\DMS$ and
starburst fraction as metal-poor dIrr analogs ($p_{\rm AD}\geq0.13$, Fisher
$p\geq0.27$); both lie above the full samples, as metal-poor galaxies form
stars faster at fixed mass. For shifts of 0.22 to 0.4\,dex, their median
${\rm SFR}_{10}/{\rm SFR}_{1000}$ is 0.05--0.09\,dex higher than in
metal-poor dIrr analogs ($p_{\rm AD}=0.01$ and 0.005 for 0.3 and 0.4\,dex),
a mild recent enhancement far below the factor of 2 of a $+0.5$\,dex burst,
and their in situ growth is lower. The metallicity criterion would thus
leave few BCD analogs, and these are not bursting either.

\begin{table}[ht!]
\caption{BCD and dIrr analogs below the shifted metallicity criterion of \citet{sanchezalmeida2008}.}
\label{tab:metalcut}
\centering
\small
\setlength{\tabcolsep}{3pt}
\begin{tabular}{lrrrrr}
\hline\hline
Shift [dex] & 0.10 & 0.22 & 0.30 & 0.40 &  \\
12+log(O/H) limit & 8.53 & 8.65 & 8.73 & 8.83 & no cut \\
\hline
$N_{\rm BCD}$ & 6 & 21 & 69 & 218 & 510 \\
$N_{\rm dIrr}$ & 52 & 142 & 231 & 321 & 372 \\
$\Delta_{\rm MS}$, BCD [dex] & $+0.24$ & $+0.18$ & $+0.16$ & $+0.17$ & $+0.09$ \\
$\Delta_{\rm MS}$, dIrr [dex] & $+0.23$ & $+0.21$ & $+0.17$ & $+0.13$ & $+0.10$ \\
$f_{\rm SB}$, BCD [\%] & 33.3 & 9.5 & 4.3 & 4.1 & 3.3 \\
$f_{\rm SB}$, dIrr [\%] & 15.4 & 8.5 & 5.2 & 3.7 & 3.2 \\
$\log({\rm SFR}_{10}/{\rm SFR}_{1000})$, BCD & $+0.25$ & $+0.12$ & $+0.11$ & $+0.05$ & $-0.01$ \\
$\log({\rm SFR}_{10}/{\rm SFR}_{1000})$, dIrr & $+0.06$ & $+0.05$ & $+0.02$ & $0.00$ & $-0.02$ \\
$p_{\rm AD}$ of the ratio & 0.118 & 0.276 & 0.013 & 0.005 & 0.50 \\
\hline
\end{tabular}
\tablefoot{The limit $12+\log({\rm O/H})<8.43$ is shifted as given and applied to the scaled-solar O/H, on which TNG50 dwarfs lie 0.22\,dex above the observed mass--metallicity relation \citep{carleton2025}; our direct O/H runs a further 0.07\,dex higher. Without a shift, one BCD analog passes. Medians; $f_{\rm SB}$ is the fraction with $\Delta_{\rm MS}>+0.5$\,dex. The final column gives the parent samples before applying the metallicity criterion.}
\end{table}

\end{appendix}

\end{document}